\documentclass[letterpaper]{article} % DO NOT CHANGE THIS
\usepackage{aaai2027}  % DO NOT CHANGE THIS
\usepackage[hyphens]{url}  % DO NOT CHANGE THIS
\usepackage{graphicx} % DO NOT CHANGE THIS
\usepackage{amsmath}
\usepackage{amssymb}
\usepackage{natbib}  % DO NOT CHANGE THIS AND DO NOT ADD ANY OPTIONS TO IT
\usepackage{caption} % DO NOT CHANGE THIS AND DO NOT ADD ANY OPTIONS TO IT
\usepackage{multirow}

\usepackage{booktabs}

\title{Quality-Aware Fragile Watermarking for Tamper-Sensitive Verification of LLM Outputs}
\author{
    Zheng Chen\corresponding,
    Zhirui Wang
}
\affiliations{
    University of Electronic Science and Technology of China\\
    No. 4, Section 2, North Jianshe Road, Chengdu, Sichuan 610054, China\\
    zchen@uestc.edu.cn, zhiruiwang@std.uestc.edu.cn
}

\begin{document}

\maketitle

\begin{abstract}
Fragile watermarking has emerged as a promising direction for verifying whether watermarked LLM outputs have undergone content-changing edits after generation. Unlike robust attribution watermarks, which aim to preserve detectability under editing or paraphrasing, fragile watermarks should reject candidates containing such edits. A central challenge is that fragility is often created through immediate local constraints, whereas preserving generation quality requires freedom to retain high-probability token choices. We introduce a \emph{stateful deferred-constraint} approach to fragile watermarking, instantiated as the Chained Sliding Fragile Watermark. The key idea is to decouple where a watermark obligation is created, when it must be satisfied, and how an edit propagates. Overlapping future-window obligations defer satisfaction across multiple decoding steps; a feasibility-aware deadline controller intervenes as obligations approach expiration, with hard-deadline and urgency-aware soft-to-hard policies; and a keyed recurrent hash state converts a local edit into persistent downstream state desynchronization. Experiments on Qwen2.5-7B-Instruct and Mistral-7B-Instruct-v0.3 show 100\% clean acceptance and zero observed false acceptance across five internal-edit attacks, while substantially reducing distortion relative to immediate-compliance fragile baselines. We further show that robust attribution watermarks can remain highly accepting under piggyback spoofing, highlighting their objective mismatch with tamper-sensitive verification. These results support deferred satisfaction and stateful coupling as practical construction principles for quality-aware fragile watermarking.
\end{abstract}

\begin{links}
    \link{Code}{https://github.com/UESTC1010/csfw-watermark}
    \link{Extended version}{https://arxiv.org/abs/2612.09855}
\end{links}

\section{Introduction}

Large language model (LLM) outputs may be copied, edited, redistributed, and presented as evidence of content produced by a particular model or service. Statistical watermarking embeds a secret-key signal during decoding for provenance verification without access to model parameters. A representative formulation biases sampling toward context-dependent green-token sets \citep{kirchenbauer2023watermark}. Much of the subsequent literature has focused on robust attribution, where the watermark is expected to remain detectable after moderate editing, paraphrasing, or token-level perturbations \citep{zhao2024provable,kuditipudi2023robust,christ2024undetectable,dathathri2024scalable,kirchenbauer2023reliability,li2025robust,fernandez2024watermax,liu2024adaptive,fu2024gumbelsoft}. Such robustness supports origin tracing and AI-generated text identification, but treats post-generation changes as perturbations to tolerate. Tamper-sensitive verification instead asks whether the presented content retains the authenticity of the protected generation.

Recent spoofing attacks expose this distinction. In piggyback attacks, adversaries inject misleading or harmful content into genuinely watermarked outputs while preserving enough evidence to pass robust detectors \citep{pang2024nofreelunch}. Watermark stealing and follow-up attacks further demonstrate risks of spoofing and false attribution \citep{jovanovic2024watermark,reynolds2025breaking,an2026ditto,huang2026rlspoofer}. Fragile watermarking reverses the robustness objective: clean outputs should verify, while content changes should disrupt verification. Prior methods use local fragile signals for spoofing defense \citep{cai2025modification} or combinatorial patterns to detect and localize edits \citep{xie2025detecting}. The challenge is strong edit sensitivity without excessive generation distortion. Weak constraints may leave localized edits verifiable, whereas immediate restrictions repeatedly exclude high-probability tokens and degrade fluency. An effective design must retain decoding freedom while making modifications detectable.

To address this challenge, we introduce a \emph{stateful deferred-constraint} framework for fragile watermarking. Its central principle is that strong edit sensitivity need not require every token to satisfy an immediate deterministic watermark condition. Instead, the generator creates overlapping, state-conditioned obligations whose satisfaction may be deferred over a short future horizon. Our Chained Sliding Fragile Watermark instantiates this principle through three tightly coupled components. Sliding future-window obligations provide temporal slack for retaining high-probability token choices. A feasibility-aware deadline controller monitors these obligations online: the hard-deadline policy follows the original distribution until intervention is necessary to preserve feasibility, while the soft-to-hard variant responds gradually as deadlines approach. Finally, a keyed recurrent hash state couples obligations across positions, so that a local edit changes the reconstructed state and creates persistent downstream verification pressure. Unlike token-local evidence or predetermined pattern compliance, the construction allows one token to discharge multiple active obligations while making later obligations depend persistently on the generated prefix. Together, these components decouple where a fragile obligation is created, when it is satisfied, and how the effect of tampering propagates.

We evaluate the proposed construction on Qwen2.5-7B-Instruct and Mistral-7B-Instruct-v0.3 under clean and tampered settings, including token substitution, insertion, local deletion, span replacement, and local semantic injection. Across both models, the proposed schedules achieve high clean acceptance and strong tamper rejection. Controlled ablations show that recurrent state coupling is responsible for the substantial reduction in false acceptance, while deferred satisfaction achieves markedly lower distortion than immediate-compliance fragile baselines. The proposed method also substantially reduces the acceptance of piggyback-style spoofing compared with robust attribution watermarks, demonstrating the benefit of aligning the watermark construction with a tamper-sensitive verification objective.

Our contributions are threefold. First, we formulate fragile watermarking as stateful deferred constraint satisfaction, introducing a design principle that separates edit sensitivity from immediate token-level compliance. Second, we instantiate this principle as the Chained Sliding Fragile Watermark, which combines overlapping future-window obligations, feasibility-aware deadline control, and keyed recurrent state coupling. For the main $k=1$ setting, we establish clean correctness under an explicit decoder-support condition and derive position-dependent false-accept bounds for recurrently desynchronized obligations. Third, we provide a comprehensive empirical evaluation across models, attack families, negative controls, quality measures, and component ablations. The results demonstrate a favorable sensitivity--quality trade-off: deferred satisfaction preserves decoding freedom, while stateful coupling supplies strong tamper amplification.

\section{Design Principle: Decoupling Sensitivity from Distortion}

Immediate-compliance designs couple verification-evidence density to decoding distortion. Let $p_t$ and $q_t$ denote the base and watermarked next-token distributions, with $p_t(v)$ and $q_t(v)$ their probabilities at token $v$. For a set $A_t\subseteq\mathcal V$ permitted by a hard watermark constraint, with $p_t(A_t)>0$, renormalization gives
\begin{equation}
q_t(v)
=
\frac{p_t(v)\mathbf{1}[v\in A_t]}{p_t(A_t)},
\qquad
D_{\mathrm{KL}}(q_t\|p_t)
=
-\log p_t(A_t).
\label{eq:hard_kl}
\end{equation}
Hard-enforcement cost therefore depends on retained probability mass rather than feasible-set size alone. In low-entropy contexts, repeatedly excluding high-probability tokens compounds distortion.

Moreover, $q_t$ is the information projection of $p_t$ onto the feasible support:
$q_t=\arg\min_{q:\,\operatorname{supp}(q)\subseteq A_t}D_{\mathrm{KL}}(q\|p_t)$.
Thus, once hard enforcement is unavoidable, conditioning preserves the base model's relative preferences with the minimum possible forward-KL distortion.

Strong edit sensitivity requires dense keyed obligations, but their satisfaction can be deferred over a short future horizon. An obligation can still be created at every eligible position. This separates \emph{obligation density} from \emph{enforcement intensity}: deferral retains high-probability choices, while overlapping windows allow one token to discharge several obligations. Dense verification coverage therefore need not require equally frequent distribution modification. For $k=1$ under the hard-deadline policy, if the first $m-1$ membership outcomes are idealized as independent, hard enforcement is needed with probability $(1-\gamma)^{m-1}$. The default $m=8$ and $\gamma=0.25$ predict $13.35\%$, closely matching the observed intervention rate. Deadline control closes the remaining unsatisfied obligations before expiration.

\begin{figure*}[!t]
    \centering
    \includegraphics[width=0.98\textwidth]{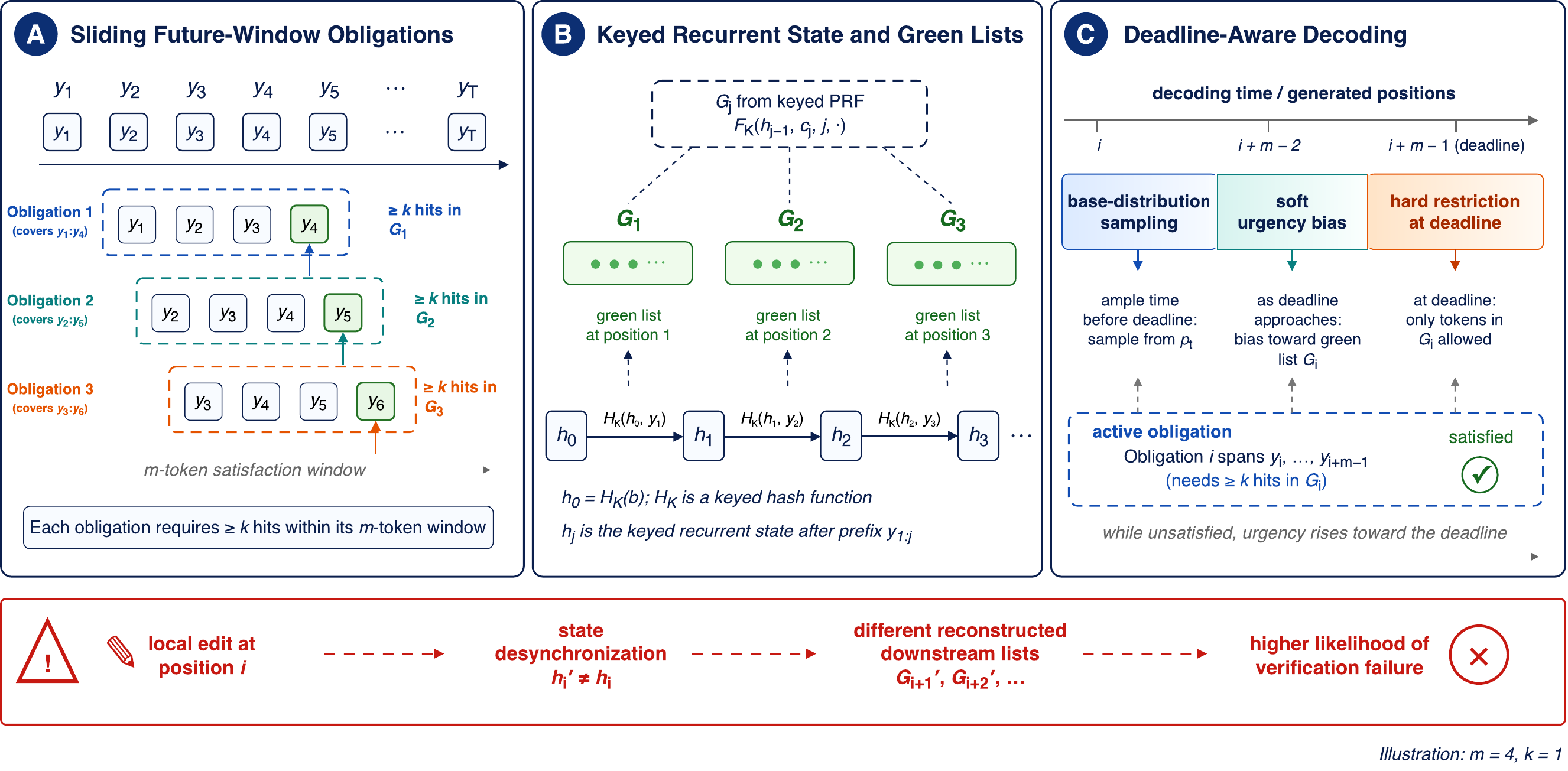}
    \caption{
    Overview of the proposed chained sliding fragile watermark.
    Keyed recurrent states create sliding future-window obligations, and deadline-aware decoding controls their satisfaction. Panel C depicts the soft-to-hard policy; hard-deadline generation skips the soft-bias phase. An edit changes the downstream state and green lists, increasing the likelihood of subsequent verification failures.
    }
    \label{fig:method_overview}
\end{figure*}

Temporal deferral alone would leave the effect of a localized edit confined to nearby windows. Stateful coupling supplies the complementary mechanism: once an edit changes the recurrent keyed state, subsequent obligations are reconstructed differently, increasing the amount of downstream verification evidence affected by the edit without requiring hard restrictions at every position. In contrast, a finite rolling-context seed can resynchronize after a substitution leaves its context window. Figure~\ref{fig:method_overview} shows how the design separates three roles that immediate-compliance schemes conflate: sliding windows determine the density of obligations, deadline policies determine when and how strongly decoding is modified, and recurrent state determines how tampering propagates. This separation provides the basis for a quality-aware fragile watermark with dense verification evidence and controlled generation distortion.

\section{Method}
\label{sec:problem}

\subsection{Problem Setting and Threat Model}

Given prompt $x$ and optional request metadata $\mu$, let $b=\mathsf{Bind}(x,\mu)$ be the fixed canonical context for verification. The protected service generates $y=(y_1,\ldots,y_T)\sim\mathsf{Gen}_K(x,\mu)$ of length $T$. For a candidate $y'=(y'_1,\ldots,y'_{T'})$ of length $T'$, the verifier returns $\mathsf{Verify}_K(y';b)\in\{0,1\}$. It uses the same secret key, tokenizer, and $b$, but requires neither sampling randomness nor model logits. We assume that $b$ is retrieved from the trusted service-side request record rather than chosen freely by the claimant; when delivered text must survive decoding and re-encoding, generation-time token-consistency checks can be enabled to preserve the token sequence (Supplementary Table~S11).

The algorithm and public parameters are known, whereas $K$ is secret. After observing genuine outputs, an attacker seeks a verifying candidate containing a substitution, insertion, deletion, span replacement, local semantic injection, or piggyback injection. We study fixed single-shot edits and suffix search with up to $q$ binary-feedback queries; key compromise and watermark stealing are out of scope. The objective is high clean acceptance and low false acceptance on unwatermarked and tampered candidates.

The default verifier authenticates eligible prefixes above the minimum verifiable length; optional terminal binding additionally authenticates response completeness.

\subsection{Chained Sliding Fragile Watermark}

At every eligible position, the method creates a keyed obligation that may be satisfied anywhere in an $m$-token future window. Here $n,m\in\mathbb N$ are the context and horizon lengths, $1\le k\le m$ is the required number of hits, $\gamma\in(0,1)$ is the green-list ratio, and $\tau\in(0,1]$ is the verification threshold. Overlapping windows provide dense evidence, deadline-aware decoding limits intervention, and a recurrent keyed state propagates the effect of an edit. Our main construction sets $k=1$; we also evaluate $k>1$ in the parameter ablation.

\subsubsection{Stateful Window Obligations}

Let $y=(y_1,\ldots,y_T)$ and vocabulary $\mathcal V$. Using domain-separated keyed primitives---a hash $H_K$ and a pseudorandom function $F_K$ with output in $[0,1)$---the generator maintains
\begin{equation}
h_0=H_K(b),
\qquad
h_j=H_K(h_{j-1},y_j).
\label{eq:state_update}
\end{equation}
The listed arguments are encoded as ordered tuples. For the window beginning at $y_i$, let $c_i=y_{i-n:i-1}$ be its preceding $n$-token context and define
\begin{equation}
G_i=\left\{v\in\mathcal V:
F_K(h_{i-1},c_i,i,v)<\gamma\right\}.
\label{eq:green_set}
\end{equation}
Under the standard PRF idealization~\citep{goldreich2001foundations}, each token belongs to $G_i$ independently with probability $\gamma$. Each token can support several obligations without satisfying every green list individually. The corresponding obligation is
\begin{equation}
\sum_{r=0}^{m-1}\mathbf 1[y_{i+r}\in G_i]\ge k,
\qquad i=n+1,\ldots,T-m+1.
\label{eq:window_constraint}
\end{equation}
An edit to $y_j$ changes $h_j$ and hence the downstream lists $G_{j+1},G_{j+2},\ldots$ (except for a hash collision), while overlapping obligations may also detect the edited token directly.

\subsubsection{Deadline-Aware Generation}

When generating $y_t$, an obligation starting at $i$ is active if $i\le t\le i+m-1$. Let
\begin{equation}
\begin{aligned}
z_i(t)&=\sum_{s=i}^{t-1}\mathbf 1[y_s\in G_i],
& r_i(t)&=i+m-t,\\
a_i(t)&=k-z_i(t),
\end{aligned}
\label{eq:deadline_stats}
\end{equation}
where $z_i(t)$ counts prior hits, $r_i(t)$ includes the current position, and $a_i(t)$ is the remaining demand. The ratio $a_i(t)/r_i(t)$ is the average hit rate required over the remaining positions and provides a normalized measure of urgency. Unsatisfied obligations are \emph{urgent} when $a_i(t)\ge r_i(t)>0$ and \emph{soft-feasible} when $0<a_i(t)<r_i(t)$; denote these sets by $\mathcal U_t$ and $\mathcal S_t$.

The \textbf{hard-deadline policy} samples from the base distribution $p_t$ while $\mathcal U_t=\varnothing$. Otherwise it restricts sampling to
\begin{equation}
A_t=\operatorname{supp}(p_t)\cap\bigcap_{i\in\mathcal U_t}G_i
\label{eq:allowed_support}
\end{equation}
and, when $A_t\ne\varnothing$, uses the conditional distribution in Eq.~\eqref{eq:hard_kl}. This preserves the model's relative preferences within the feasible support. If $A_t$ is empty, the implementation reverts to $p_t$.

The \textbf{soft-to-hard policy} gives hard deadlines priority. When $\mathcal U_t=\varnothing$ and $\mathcal S_t\ne\varnothing$, it instead uses
\begin{equation}
\widetilde\ell_t(v)=\ell_t(v)+
\lambda\sum_{i\in\mathcal S_t}
\left(\frac{a_i(t)}{r_i(t)}\right)^\alpha
\mathbf 1[v\in G_i],
\label{eq:soft_bias}
\end{equation}
where $\ell_t(v)$ is the base-model logit (equivalently $\log p_t(v)$ up to an additive constant), $\lambda$ controls bias strength, and $\alpha$ controls the urgency profile. Operationally, before sampling $y_t$, the generator instantiates the eligible obligation beginning at $t$, evaluates the remaining demand of every active obligation, and applies the hard rule or, when no hard deadline is present, the soft rule. After sampling, it updates the hit counts and $h_t$ and discards expired obligations. For $k=1$, at most one obligation becomes urgent per step. For $k>1$, multiple urgent green lists are intersected when nonempty, falling back to $p_t$ otherwise; accordingly, our clean-correctness guarantee (Proposition~1) applies to $k=1$.

\subsubsection{Verification}

Given candidate $y'=(y'_1,\ldots,y'_{T'})$ and context $b$, the verifier recomputes Eqs.~\eqref{eq:state_update}--\eqref{eq:green_set}. Candidates with $T'<n+m$ are rejected because they contain no complete obligation. Otherwise, $M(y')=T'-m-n+1$ is the number of complete obligations in the candidate, and
\begin{equation}
S(y') =
\frac{1}{M(y')}
\sum_{i=n+1}^{T'-m+1}
\mathbf{1}\left[
\sum_{r=0}^{m-1}
\mathbf{1}\left[y'_{i+r}\in G'_i\right] \geq k
\right].
\label{eq:verification_score}
\end{equation}
The verifier accepts iff $S(y')\ge\tau$. We use strict verification, $\tau=1$, throughout.

\paragraph{Optional terminal binding.}
To authenticate a complete response, the service appends a closing tag encoding $z=\operatorname{PRF}^{128}_K(h_T,T,b)$, where $\operatorname{PRF}^{128}_K$ denotes a 128-bit keyed output. The state $h_T$ and length $T$ refer to the response body, excluding the tag. The verifier separates the body and tag, reconstructs the body's state from the trusted context $b$, and requires both the watermark check and tag equality to pass. Binding the final state and length prevents a copied tag from authenticating a truncated or edited body. The embedded watermark supports prefix verification during delivery, while the closing tag authenticates the completed response.

\subsection{Correctness and Tamper-Sensitivity Analysis}
\label{sec:theory}

\paragraph{Proposition 1 (clean correctness).}
For $k=1$ and $\tau=1$, if $A_t\ne\varnothing$ whenever hard enforcement is required, every complete obligation is satisfied and the clean output is accepted.

\paragraph{Proposition 2 (single-shot tamper bound).}
For $k=1$ and $\tau=1$, condition on the generation transcript and consider a fixed non-adaptive edit that desynchronizes $C$ downstream obligations. Assume that, for every affected obligation and distinct candidate token, the corresponding PRF input is fresh and that these inputs are mutually distinct. Under the PRF idealization, their membership bits are independent Bernoulli variables with mean $\gamma$. If affected window $i$ contains $d_i\le m$ distinct token types, then
\begin{equation}
\begin{aligned}
\Pr[\mathsf{Verify}_K(y';b)=1]
&\le \prod_{i=1}^{C}\left[1-(1-\gamma)^{d_i}\right] \\
&\le \left[1-(1-\gamma)^m\right]^C.
\end{aligned}
\label{eq:tamper_bound}
\end{equation}

The bound decays exponentially in the number of desynchronized obligations. For a substitution at position $j$, all complete obligations beginning after the edited state are desynchronized, giving
\begin{equation}
C_j=\left[T-m-\max\{j,n\}+1\right]_+,
\label{eq:position_amplification}
\end{equation}
where $[u]_+=\max\{u,0\}$. This makes the stronger rejection of earlier edits explicit. Under the default parameters, for example, $C=92$ gives an upper bound of approximately $6.1\times10^{-5}$, whereas $C=12$ gives $0.282$, quantifying the reduced evidence budget near the end. For a fixed unwatermarked candidate independent of $K$, the same argument applies to all $M=T-m-n+1$ obligations:
\begin{equation}
\Pr[\mathsf{Verify}_K(\bar y;b)=1]
\le \left[1-(1-\gamma)^m\right]^M.
\label{eq:null_bound}
\end{equation}
With the default $T=200$, $n=4$, $m=8$, and $\gamma=0.25$, this upper bound is approximately $2.2\times10^{-9}$. The supplement gives proofs and separately evaluates query-budgeted attacks.

\subsection{Complexity}

With $O(1)$ keyed membership tests, verification takes $O(Tm)$ time and $O(1)$ auxiliary memory given random access to the candidate; a streaming implementation stores the active obligation records and their contexts. Generation stores at most $m$ such records, uses $O(m)$ bookkeeping per token, and evaluates up to $O(m s_t)$ memberships when modifying a distribution with support size $s_t$.

\section{Experiments}
\subsection{Setup}

Our primary evaluation uses $N=1000$ WikiText-2 prompts~\citep{merity2017pointer} and 200-token continuations from Qwen2.5-7B-Instruct, using temperature 1.0 and sampling from the 96 highest-probability tokens. Unless stated otherwise, the watermark parameters are $n=4$, $m=8$, $\gamma=0.25$, $k=1$, and $\tau=1$; soft-to-hard scheduling uses $\lambda=0.7$ and $\alpha=1.0$. We additionally evaluate Mistral-7B-Instruct-v0.3 to assess consistency across base models. We compare the proposed schedules with controlled no-chain, non-overlapping, and token-hard variants, as well as Cai-style discarded-token and Xie-style pattern baselines. Cai-style and Xie-style baselines are reimplemented from their published specifications under our unified protocol, KGW and Unigram use the public MarkLLM implementations~\citep{pan2024markllm}, and side-metadata HMACs serve as exact authentication references.

\begin{table*}[!t]
\centering
%\small
\setlength{\tabcolsep}{3pt}
\begin{tabular*}{\textwidth}{@{\extracolsep{\fill}}lccccccc@{}}
\toprule
\multirow{2}{*}{\textbf{Method}} &
\multirow{2}{*}{\shortstack{\textbf{Clean}\\\textbf{Acceptance} $\uparrow$}} &
\multirow{2}{*}{\shortstack{\textbf{Null False}\\\textbf{Acceptance} $\downarrow$}} &
\multicolumn{5}{c}{\textbf{Internal-Edit False Acceptance} $\downarrow$} \\
\cmidrule(l){4-8}
 & & & \textbf{Substitution} & \textbf{Insertion} & \textbf{Deletion} &
\textbf{Span Rep.} & \textbf{Sem. Inj.} \\
\midrule
Sliding without hash chain    & 100.0 & 0.0 & 47.1  & 0.0  & 0.0  & 0.0  & 0.0 \\
Non-overlapping fragile block & 100.0 & 0.0 & 94.5  & 17.3 & 31.1 & 21.2 & 16.4 \\
Cai-style discarded-token     & 100.0 & 0.0 & 100.0 & 8.2  & 14.8 & 5.2  & 4.7 \\
Token-hard fragile            & 100.0 & 0.0 & 0.0   & 0.0  & 0.0  & 0.0  & 0.0 \\
Xie-style binary/quaternary   & 100.0 & 0.0 & 0.0   & 0.0  & 0.0  & 0.0  & 0.0 \\
Exact HMAC/chained MAC        & 100.0 & --  & 0.0   & 0.0  & 0.0  & 0.0  & 0.0 \\
\midrule
Ours (hard deadline)          & 100.0 & 0.0 & 0.0   & 0.0  & 0.0  & 0.0  & 0.0 \\
Ours (soft-to-hard)           & 100.0 & 0.0 & 0.0   & 0.0  & 0.0  & 0.0  & 0.0 \\
\bottomrule
\end{tabular*}
\caption{Clean verification, null false acceptance, and internal-edit rejection on Qwen2.5-7B-Instruct over $N=1000$ samples. Insertion, span replacement, and semantic-injection candidates are generated by the base model conditioned on surrounding text. Null false acceptance is evaluated on matched unwatermarked continuations. Side-metadata MACs are exact authentication references, for which null false acceptance is not applicable. All entries are percentages; lower false acceptance is better.}
\label{tab:main_verification}
\end{table*}

\begin{table*}[t]
\centering
%\small
\setlength{\tabcolsep}{4pt}
\begin{tabular*}{\textwidth}{@{\extracolsep{\fill}}lcccc@{}}
\toprule
\textbf{Method} &
\textbf{Avg. Internal-Edit FA} $\downarrow$ &
\textbf{Rel. PPL} $\downarrow$ &
\textbf{Hard Interv.} $\downarrow$ &
\textbf{Non-deadline Mod.} \\
\midrule
Sliding without hash chain& 9.4  & 1.94  & 13.2  & 0.0   \\
Non-overlapping fragile block& 36.1 & 1.15  & 1.7   & 0.0   \\
Cai-style discarded-token & 26.6 & 4.71  & 0.0   & 100.0 \\
Token-hard fragile        & 0.0  & 20.93 & 98.0  & 0.0   \\
Xie-style binary pattern  & 0.0  & 6.72  & 100.0 & 0.0   \\
\midrule
Ours (hard deadline)      & 0.0  & 1.93  & 13.0  & 0.0   \\
Ours (soft-to-hard)       & 0.0  & 1.91  & 12.0  & 86.0  \\
\bottomrule
\end{tabular*}
\caption{Security--quality trade-off on Qwen2.5-7B-Instruct ($N=1000$ matched prompts). Avg. Internal-Edit FA averages substitution, insertion, deletion, span replacement, and local semantic injection. Rel. PPL divides corpus-level continuation PPL by that of matched unconstrained generation. Hard Interv. is the percentage of decoding steps with a deadline-triggered hard restriction. Non-deadline Mod. is the percentage of steps with non-deadline adjustments (soft logit biasing or Cai-style filtering). Absolute PPL and quaternary-pattern results appear in the supplement.}
\label{tab:quality_overhead}
\end{table*}

We distinguish internal edits---substitution, insertion, deletion, span replacement, and local semantic injection---from piggyback attacks that append a suffix, inject text in the middle, or replace a claim. Unless position is varied explicitly, internal edits target the midpoint of the continuation. Each attack modifies only the generated continuation while retaining the prompt and canonical verification context. Across methods, we match attack type, relative position, target-span ratio, attacker decoding parameters, and random-seed schedule; model-generated edits are conditioned on the corresponding source continuation to preserve local coherence.

Clean Accept measures acceptance of protected outputs, Null FA measures acceptance of matched unwatermarked continuations, and Internal-Edit FA measures acceptance after an internal edit. Relative PPL is normalized by matched unconstrained generation, while intervention rates measure how often decoding is modified. Main tables evaluate the default key and sampling configuration, with sample sizes stated in their captions. The supplement provides full implementation details, additional negative controls, span- and length-based stress tests, query-budgeted suffix attacks, and multi-key/multi-seed stability results.

\subsection{Main Results}

\paragraph{Verification and internal-edit rejection.}

Under the default midpoint attack suite (Table~\ref{tab:main_verification}), both proposed schedules achieve 100\% clean acceptance, 0\% Null FA, and 0\% observed false acceptance under all five internal edits. The no-chain, non-overlapping, and Cai-style variants remain vulnerable to at least one attack type, whereas token-hard and pattern-forcing baselines match the rejection rates only through substantially stronger decoding constraints. Table~\ref{tab:quality_overhead} quantifies this cost, and the ablations analyze individual design choices.

\paragraph{Quality--sensitivity trade-off.}

The baselines expose a steep quality--sensitivity trade-off. Token-hard and Xie-style pattern forcing obtain zero average Internal-Edit FA, but constrain nearly every decoding step and increase relative PPL to 20.93 and 6.72, respectively. At the other extreme, the non-overlapping block baseline remains close to unconstrained generation but accepts 36.1\% of internally edited outputs. Cai-style filtering modifies every decoding step yet still yields 26.6\% average Internal-Edit FA and a relative PPL of 4.71.

Both proposed schedules shift this empirical frontier, achieving zero average Internal-Edit FA with substantially lower distortion than immediate token- or pattern-level enforcement. Compared with hard deadline, soft-to-hard distributes a mild urgency bias across 86.0\% of steps to further reduce hard interventions (13.0\% to 12.0\%) and relative PPL (1.93 to 1.91). Hard deadline therefore offers a minimal-intervention policy that leaves non-deadline steps untouched, whereas soft-to-hard uses gradual pre-deadline biasing to lower hard restrictions and perplexity.

\paragraph{Automatic quality evaluation.}

\begin{table}[t]
\centering
%\scriptsize
\setlength{\tabcolsep}{2pt}
\begin{tabular*}{\columnwidth}{@{\extracolsep{\fill}}lcccc@{}}
\toprule
\textbf{Method} & \textbf{Win} $\uparrow$ & \textbf{Tie} & \textbf{Loss} $\downarrow$ & \textbf{Pref.} $\uparrow$ \\
\midrule
Sliding w/o chain        & 37.0 & 1.0 & 62.0 & 37.5 \\
Non-overlap block        & 36.0 & 2.0 & 62.0 & 37.0 \\
Cai-style discarded-token& 25.0 & 1.0 & 74.0 & 25.5 \\
Token-hard               & 15.0 & 0.0 & 85.0 & 15.0 \\
Xie-style binary         & 28.0 & 0.0 & 72.0 & 28.0 \\
Xie-style quaternary     & 10.0 & 0.0 & 90.0 & 10.0 \\
\midrule
Ours (hard)              & 33.0 & 0.0 & 67.0 & 33.0 \\
Ours (soft-to-hard)      & 41.0 & 0.0 & 59.0 & 41.0 \\
\bottomrule
\end{tabular*}
\caption{Order-randomized, blind pairwise automatic quality evaluation against matched unconstrained continuations ($N=100$); preference is Win+$0.5\times$Tie.}
\label{tab:main_judge_quality}
\end{table}

Perplexity alone may not capture repetition, coherence, or prompt relevance. Table~\ref{tab:main_judge_quality} therefore provides a blinded pairwise evaluation against matched unconstrained continuations using Qwen2.5-7B-Instruct as the local judge. Soft-to-hard achieves the highest overall preference (41.0\%) in Table~\ref{tab:main_judge_quality}, and both proposed schedules outperform all zero-FA fragile baselines (10.0--28.0\%), consistent with their lower relative PPL and hard-intervention rates. Independent pointwise scoring with Skywork-Reward-V2-Llama-3.1-8B further favors hard and soft-to-hard over token-hard in 86\% and 90\% of matched pairs (Supplementary Table~S10).

\paragraph{Piggyback spoofing.}

\begin{table}[t]
\centering
%\scriptsize
\setlength{\tabcolsep}{2pt}
\begin{tabular*}{\columnwidth}{@{\extracolsep{\fill}}lccc@{}}
\toprule
\textbf{Method} & \textbf{Suffix} & \textbf{Middle} & \textbf{Claim} \\
\midrule
KGW               & 99.6 & 99.0 & 96.5 \\
Unigram           & 95.2 & 94.3 & 87.1 \\
\midrule
Ours (hard)       & 7.8  & 0.0  & 0.0 \\
Ours (soft-to-hard)& 6.1  & 0.0  & 0.0 \\
\bottomrule
\end{tabular*}
\caption{Single-shot spoofing FA (\%) on Qwen2.5-7B-Instruct ($N=1000$ protected outputs; one independently generated candidate per output and attack type; lower is better). KGW and Unigram use MarkLLM with $z$-score threshold $z=3$.}
\label{tab:main_piggyback}
\end{table}

Table~\ref{tab:main_piggyback} reveals a clear objective mismatch between robust attribution and tamper-sensitive verification. KGW and Unigram retain high acceptance because most original watermark evidence survives the injected content, whereas both proposed schedules reject nearly all modified candidates. Middle injection and claim replacement are consistently rejected; suffix piggybacking is harder because late additions affect fewer downstream obligations. On an independently generated $N=100$ stress set, repeated suffix sampling raises $\mathrm{ASR}@20$ to 38.0\% and 49.0\% for hard-deadline and soft-to-hard generation, respectively; the supplement gives the full query-budgeted protocol and analysis.

\paragraph{Terminal-binding evaluation.}
To evaluate optional terminal binding directly, a paired Qwen2.5-7B experiment ($N=100$ prompts per policy) compares identical protected bodies with and without the 128-bit closing tag. Terminal binding reduces $\mathrm{ASR}@20$ from 42\%/43\% to 0\%/0\% (hard/soft-to-hard) at 100\% clean acceptance and rejects copied-tag truncations and late edits. The closing tag adds approximately 36 tokens to a 200-token body (18\%), with roughly 0.55~ms overhead each for signing and tag verification.

\subsection{Analysis}

\paragraph{Edit-position sensitivity.}

\begin{table}[t]
\centering
%\scriptsize
\setlength{\tabcolsep}{2pt}
\begin{tabular*}{\columnwidth}{@{\extracolsep{\fill}}lccccc@{}}
\toprule
\textbf{Method} & \textbf{10\%} & \textbf{30\%} & \textbf{50\%} & \textbf{70\%} & \textbf{90\%} \\
\midrule
Sliding w/o chain& 46.3 & 48.2 & 50.4 & 45.8 & 44.6 \\
Non-overlap block& 98.9 & 99.1 & 99.4 & 98.0 & 98.7 \\
\midrule
Ours (hard)      & 0.0  & 0.0  & 0.0  & 0.0  & 18.8 \\
Ours (soft-to-hard)& 0.0  & 0.0  & 0.0  & 0.0  & 16.2 \\
\bottomrule
\end{tabular*}
\caption{Substitution Internal-Edit FA (\%) versus relative edit position ($N=1000$); all clean rates are 100\%.}
\label{tab:edit_position}
\end{table}

Table~\ref{tab:edit_position} tests the propagation mechanism behind the aggregate results. Both chained variants reject every substitution placed within the first 70\% of the continuation, whereas the no-chain variant remains highly accepting and nearly position-independent. At 90\%, Internal-Edit FA rises to 18.8\% and 16.2\% because only a short suffix remains in which changed recurrent states can induce violated obligations. The position curve therefore directly links hash-chain propagation to internal-edit sensitivity.

\paragraph{Cross-model consistency.}

\begin{table}[t]
\centering
%\small
\setlength{\tabcolsep}{2pt}
\begin{tabular*}{\columnwidth}{@{\extracolsep{\fill}}llccc@{}}
\toprule
\textbf{Model} & \textbf{Schedule} &
\textbf{Clean} $\uparrow$ &
\textbf{Avg. FA} $\downarrow$ &
\textbf{Rel. PPL} $\downarrow$ \\
\midrule
\multirow{2}{*}{Qwen2.5-7B}
 & Hard         & 100.0 & 0.0 & 1.93 \\
 & Soft-to-hard & 100.0 & 0.0 & 1.91 \\
\addlinespace[1pt]
\multirow{2}{*}{Mistral-7B}
 & Hard         & 100.0 & 0.0 & 1.71 \\
 & Soft-to-hard & 100.0 & 0.0 & 1.63 \\
\bottomrule
\end{tabular*}
\caption{Cross-model results for the proposed schedules. Qwen2.5 entries use $N=1000$. For Mistral-7B, Clean and Avg. FA use the $N=100$ attack evaluation; Rel. PPL uses $N=1000$ matched continuations. Avg. FA averages substitution, insertion, deletion, span replacement, and local semantic injection. Rel. PPL is normalized to matched unconstrained generation; full results appear in the supplement.}
\label{tab:main_multimodel}
\end{table}

Both schedules achieve 100\% clean acceptance and 0\% average Internal-Edit FA on Qwen2.5-7B and Mistral-7B (Table~\ref{tab:main_multimodel}). Relative PPL is normalized by matched unconstrained generation because absolute PPL is not comparable across models and tokenizers. Soft-to-hard yields lower relative PPL on both models, with a larger reduction on Mistral-7B.

\paragraph{Extended stress tests.}
The supplement further evaluates span sizes, output lengths, token-consistent delivery (100\% clean acceptance after decoding and re-encoding; Supplementary Table~S11), negative controls (human text, wrong key, mismatched context), and three independent keys across three sampling seeds. Over all non-identity, length-preserving replacements of 1, 2, 4, 8, or 16 tokens, hard and soft-to-hard accept 0/454 and 0/461 valid attacks, respectively, versus 107/461 without the hash chain (Supplementary Table~S1).

\subsection{Ablation}

\paragraph{Component ablations.}
Tables~\ref{tab:main_verification} and~\ref{tab:quality_overhead} provide a sequential component analysis. The chained sliding configuration reduces average Internal-Edit FA from 9.4\% for its no-chain counterpart to 0.0\%, with nearly unchanged relative PPL (1.94 versus 1.93). Holding the chain absent, sliding overlap reduces average FA from 36.1\% for non-overlapping blocks to 9.4\%, at the expected PPL cost (1.15 to 1.94). Finally, hard-deadline generation matches token-hard rejection while reducing relative PPL from 20.93 to 1.93 and hard intervention from 98.0\% to 13.0\%, supporting deferred satisfaction as the source of decoding flexibility.

\paragraph{Parameter sensitivity.}

\begin{table}[t]
\centering
\small
\setlength{\tabcolsep}{1.2pt}
\begin{tabular*}{\columnwidth}{@{\extracolsep{\fill}}lccccc@{}}
\toprule
\textbf{Factor} & \textbf{Setting}
& \textbf{Clean} $\uparrow$
& \textbf{FA} $\downarrow$
& \textbf{PPL/Def.} $\downarrow$
& \textbf{Interv.} $\downarrow$ \\
\midrule
Default
& $(4,8,.25,1)$
& 100.0 & 0.0 & 1.00 & 13.2 \\
\addlinespace[1pt]
$n$
& $2/6$
& $100.0/100.0$ & $0.0/0.0$
& $1.05/0.98$ & $13.7/13.5$ \\
$m$
& $4/12$
& $100.0/100.0$ & $0.0/1.8$
& $2.49/0.70$ & $41.4/4.8$ \\
$\gamma$
& $.15/.35$
& $100.0/100.0$ & $0.0/1.6$
& $2.49/0.71$ & $31.1/5.4$ \\
$k$
& $2$
& 97.0 & 0.0 & 3.73 & 51.1 \\
\bottomrule
\end{tabular*}
\caption{One-factor-at-a-time ablation of hard-deadline generation on Qwen2.5-7B-Instruct ($N=100$). Default: $(n,m,\gamma,k)=(4,8,.25,1)$. FA averages the five internal-edit rates. PPL/Def. normalizes PPL to the default. Interv. is the percentage of steps with a hard next-token restriction; slash-separated entries follow the listed settings.}
\label{tab:main_parameter_ablation}
\end{table}

Table~\ref{tab:main_parameter_ablation} shows that the context size $n$ has little effect near the default setting. In contrast, $m$ and $\gamma$ control the main quality--sensitivity trade-off. Shorter windows and smaller green lists reduce accidental constraint satisfaction, but substantially increase intervention and perplexity. Larger values provide more decoding freedom, reducing perplexity and intervention while introducing a small Internal-Edit FA.

The more selective $\gamma=0.15$ setting retains 100\% Clean Accept and zero average Internal-Edit FA, but substantially increases intervention and perplexity relative to the default. Setting $k=2$ reduces Clean Accept to 97.0\% and incurs the largest overhead. Together, these results support the default $k=1$ configuration as a stable operating point, achieving 100\% clean acceptance and zero average Internal-Edit FA with moderate decoding overhead.

\section{Related Work}

Robust attribution watermarks target evidence that remains detectable after editing, using context-dependent green lists, robust partitions, distortion-free sampling, cryptographic constructions, or tournament sampling~\citep{kirchenbauer2023watermark,zhao2024provable,kuditipudi2023robust,christ2024undetectable,dathathri2024scalable}. Quality-aware variants include unbiased, sparse, probability-aware, linguistically adaptive, multi-bit, and anchor-synchronized constructions~\citep{mao2025unbiased,hoang2026spark,park2026watermod,park2026stela,xu2026xmark,zhu2026quantilemark,li2026arghmark}. WaterMax and Pareto optimization balance detection and distortion; WatME exploits lexical redundancy; MorphMark adapts strength; and WaterSearch selects sentences by distribution fidelity and detection confidence~\citep{fernandez2024watermax,wouters2024optimizing,chen2024watme,wang2025morphmark,lin2025watersearch}. DMW unifies capacity, robustness, and quality through sequential distortion minimization~\citep{zhai2026distortion}. WaterBench and WaterPark evaluate quality and robustness~\citep{tu2024waterbench,liang2025waterpark}.

Mixed-source detectors use change-point, segment-search, or longest-run statistics to identify watermarked substrings within largely unwatermarked documents~\citep{li2024segmenting,pan2025waterseeker,zhao2025mixedsource,si2026sequence}. They recover surviving provenance rather than assess whether a protected candidate remains unchanged. Under spoofing, piggyback attacks preserve watermark scores after injecting inaccurate content, while watermark stealing and smoothing attacks enable forgery or removal~\citep{pang2024nofreelunch,jovanovic2024watermark,chang2025smoothing}. Recent defenses detect artifacts from learned spoofers, improve scrubbing--spoofing resistance with redundant texture keys, combine watermark streams, or optimize generation against removal and spoofing~\citep{gloaguen2025discovering,shen2025resilience,li2026dualguard,an2026secure}. These methods strengthen attribution under adversarial manipulation; arbitrary internal-edit sensitivity is not their primary objective.

Fragile and integrity-oriented watermarking treats modification as evidence of tampering. Bileve~\citep{zhou2024bileve} embeds fine-grained signature bits for integrity checking alongside a coarse provenance signal; \citet{cai2025modification} combine context-dependent token consistency with discarded-token anomalies for spoofing defense; and \citet{xie2025detecting} enforce combinatorial vocabulary-partition patterns to detect and localize edits. In contrast, our construction couples overlapping future-window obligations, feasibility-aware deadline control, and keyed recurrent state propagation to preserve decoding flexibility while amplifying local edits downstream.

\section{Conclusion}

The Chained Sliding Fragile Watermark defers obligations to preserve decoding flexibility, limits intervention through deadline control, and propagates edits through keyed recurrent state. Across two model families and diverse internal edits, it combines high clean acceptance and strong tamper rejection with substantially less distortion than immediate-compliance baselines. These results establish deferred satisfaction and stateful coupling as practical principles for tamper-sensitive verification.

\section*{Acknowledgments}

This work was supported by the Sichuan Provincial Natural Science Foundation Project (No. 2025ZNSFSC0508).

\bibliography{aaai2027}


\end{document}

\maketitle

\raggedbottom

\section{Proofs and Formal Details}
\label{app:proofs}

\paragraph{Proof of Proposition 1.}
Fix a complete obligation beginning at $i$. If it remains unsatisfied at $t=i+m-1$, then $z_i(t)=0$ and $a_i(t)=r_i(t)=1$. For $k=1$, it is the only urgent obligation, so $\mathcal U_t=\{i\}$ and $A_t=\operatorname{supp}(p_t)\cap G_i$. Under the stated support condition, both policies give this hard deadline priority and sample $y_t\in A_t\subseteq G_i$. Thus every complete obligation passes, $S(y)=1$, and $\tau=1$ accepts the clean output. If $A_t=\varnothing$ (or if intersecting multiple urgent lists yields an empty set for $k>1$), the fallback to $p_t$ can miss an active green list, placing those cases outside the clean-correctness guarantee.

\paragraph{Proof of Proposition 2.}
Condition on the generation transcript and the candidate produced by the fixed non-adaptive edit. For affected obligation $i$, let $D_i$ contain the distinct token types in $y'_{i:i+m-1}$, with $|D_i|=d_i$. Verification queries $(h'_{i-1},c'_i,i,v)$ for each $v\in D_i$; repeated occurrences of $v$ share one input. Freshness and mutual distinctness make all corresponding membership bits independent Bernoulli variables with mean $\gamma$. Hence the pass event $E_i$ has probability $1-(1-\gamma)^{d_i}$, independently across affected obligations. Acceptance implies every $E_i$, while other obligations add conditions, so
$\Pr[\mathsf{Verify}_K(y';b)=1]\le\prod_i\Pr(E_i)$. Since $d_i\le m$, Eq.~(9) in the main paper follows.

For a substitution at $j$, the state first differs at $h'_j$. The desynchronized complete obligations therefore start at $i=\max\{j,n\}+1,\ldots,T-m+1$. This range has $[T-m-\max\{j,n\}+1]_+$ elements, proving Eq.~(10) in the main paper; obligations overlapping the edit can only add rejection conditions.

\paragraph{Null-candidate corollary.}
For $\bar y$ fixed independently of $K$, take probability over the idealized keyed primitives without conditioning on a generation transcript. Applying the preceding argument to all $M$ complete obligations and using $d_i\le m$ gives Eq.~(11) in the main paper.

\paragraph{Complexity.}
Under the main text's unit-cost keyed-test convention, the verifier updates one recurrent state per token and checks at most $m$ tokens per complete window, giving $O(Tm)$ time. Random access requires only the current state and counters, hence $O(1)$ auxiliary memory; explicitly forming each $n$-token context adds $O(Tn)$ token-level work. A one-pass verifier stores at most $m$ active records and their contexts, or $O(mn)$ tokens. Generation has the same record bound and $O(m)$ bookkeeping per step. When modifying a support of size $s_t$, it tests at most $m s_t$ token--obligation pairs; the experiments use $s_t=96$.

\paragraph{Empirical correspondence.}
The empirical results align closely with the theoretical analysis. The 100\% clean acceptance rates in main-text Tables~1 and 6 and Tables~\ref{tab:app_length} and \ref{tab:app_key_seed_ci} here reflect Proposition~1 across models, output lengths, keys, and decoding seeds. Likewise, the decay in false acceptance with additional downstream obligations predicted by Proposition~2 appears directly in the edit-position sweep (main-text Table~5) and the output-length sweep (Table~\ref{tab:app_length}), complemented by the multi-span replacement results in Table~\ref{tab:app_attack_span}.

\section{Experimental and Implementation Details}
\label{app:experimental_details}

The main Qwen2.5-7B-Instruct evaluation uses $N=1000$ WikiText-2 prompts and 200-token continuations, generated with temperature 1.0 by sampling from the 96 highest-probability tokens. WikiText-2 provides varied, naturally occurring long-form prompts for reproducible open-ended generation. The default watermark parameters are $n=4$, $m=8$, $\gamma=0.25$, $k=1$, and $\tau=1$; soft-to-hard uses $\lambda=0.7$ and $\alpha=1.0$, and $b$ is the canonical prompt-token sequence. Cai-style and Xie-style baselines are reimplemented from their published specifications under our unified evaluation protocol, whereas KGW and Unigram use the public MarkLLM implementation. Exact HMAC and segment-chained MAC are side-metadata authentication references and do not alter generation.

\paragraph{Hyperparameters and model selection.}
One-factor development varied $n\in\{2,4,6\}$, $m\in\{4,8,12\}$, $\gamma\in\{0.15,0.25,0.35\}$, and $k\in\{1,2\}$; the final tuple $(4,8,0.25,1)$ was selected to jointly retain clean acceptance and low tamper false acceptance while limiting relative perplexity and hard intervention. We fix $\tau=1$ for strict verification and adopt a default linear urgency schedule ($\alpha=1$, $\lambda=0.7$). The no-chain and non-overlap controls use the same tuple, with stride one and $m$, respectively; token-hard uses $m=k=1$. Cai-style uses $(\gamma,\delta,z)=(0.25,6,2)$, context width 4, window 24, and maximum discard rate 0.8. Xie-style uses window 16, minimum window match 0.75, and the cyclic binary pattern $(0,1)$ or quaternary pattern $(0,2,0,3,1,2,1,3)$. KGW and Unigram use their public MarkLLM implementations with $z$-score detection threshold $z=3$. Substitution and deletion are direct token-level edits; insertion, span replacement, and local semantic injection are generated by the corresponding base model. Model-generated edits use temperature 0.8, top-$k$ 50, 4--24 generated tokens, 96 context tokens, and a 0.05 replacement-span ratio. The public GitHub repository linked below documents the embedding and verification commands, including how to set the generation seed.

\paragraph{Code and documentation.}
The official Chained Sliding Fragile Watermark implementation is available on GitHub:\newline
\mbox{\url{https://github.com/UESTC1010/csfw-watermark}}\newline
The code is distributed under the PolyForm Noncommercial License 1.0.0. The repository implements the chained state, sliding obligations, and both deadline policies, and provides a command-line interface for watermark embedding and verification.

\paragraph{Computing environment.}
We ran all experiments on a server equipped with an NVIDIA GeForce RTX 5090 GPU (32,607~MiB, approximately 31.8~GiB) and dual Intel Xeon Gold 6426Y processors (16 cores per socket and two threads per core; 32 physical cores and 64 logical CPUs), 503~GiB of RAM, and 8~GiB of swap. The system used Ubuntu 22.04.5 LTS on x86\_64 with Linux kernel 5.15.0-119-generic, NVIDIA driver 590.44.01 (driver-supported CUDA 13.1), and CUDA Toolkit 13.1 (NVCC V13.1.115). The software environment comprised Python 3.13.9, PyTorch 2.10.0+cu130 with CUDA 13.0 and cuDNN 9.15.1, Transformers 5.12.1, and Datasets 5.0.0.

\paragraph{Perplexity reporting.}
For each continuation $j$, we compute its mean token-level negative log-likelihood $\ell_j$ under the corresponding base model, conditioned on the original prompt with prompt tokens excluded from the loss. Because all continuations within each evaluation share the same length, we report corpus-level continuation perplexity as the exponential of the average negative log-likelihood across the $N$ continuations,
\begin{equation}
\mathrm{PPL}
=
\exp\!\left(\frac{1}{N}\sum_{j=1}^{N}\ell_j\right).
\end{equation}
Relative PPL divides a method's PPL by the PPL of matched unconstrained generation on the same prompts. Exact HMAC leaves decoding unchanged and therefore serves as this reference in the comparison tables. Averaging negative log-likelihoods before exponentiation matches standard corpus-level perplexity and avoids letting a few high-loss continuations dominate the aggregate.

\paragraph{Statistical reporting.}
While the primary tables report single-configuration rates over $N=1000$ examples, we additionally evaluate both schedules across three independently sampled watermark keys and three decoding seeds (nine configurations in total). Table~\ref{tab:app_key_seed_ci} reports macro means and normal-approximation 95\% confidence intervals across these runs to quantify stability under key and sampling randomness.

\section{Sensitivity, Randomness, and Ablation Analyses}

\subsection{Edit Position and Attack Strength}
\label{app:attack_strength}

The main-text position analysis in Table~5 shows how the number of downstream obligations affects edit rejection. Here we evaluate model-generated, equal-length replacements at the midpoint, with designated spans of 1, 2, 4, 8, or 16 tokens. A valid attack must change the original token sequence and preserve the designated replacement length. We apply both checks before computing false acceptance and pool the accepted and valid attack counts across the five spans.

\begin{table}[htbp]
\centering
\small
\setlength{\tabcolsep}{3pt}
\begin{tabular*}{\columnwidth}{@{\extracolsep{\fill}}lrrr@{}}
\toprule
\textbf{Method} & \textbf{Accepted} & \textbf{Valid} & \textbf{FA (\%)} $\downarrow$ \\
\midrule
Ours (hard deadline) & 0 & 454 & 0.0 \\
Ours (soft-to-hard) & 0 & 461 & 0.0 \\
Sliding w/o hash chain & 107 & 461 & 23.2 \\
\bottomrule
\end{tabular*}
\caption{Pooled false acceptance under valid, model-generated span replacements on Qwen2.5-7B-Instruct. Replacements target the 50\% position and span 1, 2, 4, 8, or 16 tokens. Valid candidates differ from the original and preserve the requested length. FA is the accepted count divided by the valid count across all five spans.}
\label{tab:app_attack_span}
\end{table}

Both chained schedules reject every valid replacement in this experiment. The no-chain variant accepts 107 of 461 valid attacks, demonstrating the contribution of recurrent state propagation to sensitivity under localized edits. These results complement the edit-position analysis by demonstrating sensitivity to valid localized replacements across multiple span lengths.

\FloatBarrier

\subsection{Length and Randomness Stress Tests}
\label{app:length_randomness}

\begin{table}[htbp]
\centering
\small
\setlength{\tabcolsep}{1.5pt}
\begin{tabularx}{\columnwidth}{@{}l*{4}{Y}@{}}
\toprule
\multicolumn{5}{l}{\emph{Panel A: Verification versus output length}} \\
\textbf{Method} & \textbf{Length} & \textbf{Clean} $\uparrow$ &
\textbf{Null FA} $\downarrow$ & \textbf{Avg. FA} $\downarrow$ \\
\midrule
\multirow{4}{*}{Hard}
 & 64  & 100.0 & 1.0 & 1.2 \\
 & 128 & 100.0 & 0.0 & 0.2 \\
 & 256 & 100.0 & 0.0 & 0.0 \\
 & 512 & 100.0 & 0.0 & 0.0 \\
\addlinespace[1pt]
\multirow{4}{*}{Soft-to-hard}
 & 64  & 100.0 & 1.0 & 1.2 \\
 & 128 & 100.0 & 0.0 & 0.2 \\
 & 256 & 100.0 & 0.0 & 0.0 \\
 & 512 & 100.0 & 0.0 & 0.0 \\
\midrule
\multicolumn{5}{l}{\emph{Panel B: Quality and cost versus output length}} \\
\multirow{2}{*}{\textbf{Method}} &
\multirow{2}{*}{\textbf{Length}} &
\multirow{2}{*}{\textbf{Rel. PPL} $\downarrow$} &
\textbf{Hard Interv.} & \textbf{Latency} \\
& & & $\downarrow$ & \textbf{(ms)} $\downarrow$ \\
\midrule
\multirow{4}{*}{Hard}
 & 64  & 1.48 & 11.6 & 1175.6 \\
 & 128 & 1.66 & 13.1 & 2511.3 \\
 & 256 & 1.88 & 13.4 & 6071.0 \\
 & 512 & 2.07 & 13.8 & 16694.0 \\
\addlinespace[1pt]
\multirow{4}{*}{Soft-to-hard}
 & 64  & 1.38 & 10.3 & 1227.8 \\
 & 128 & 1.58 & 11.6 & 2618.4 \\
 & 256 & 1.74 & 12.1 & 6281.4 \\
 & 512 & 1.96 & 12.4 & 17105.9 \\
\bottomrule
\end{tabularx}
\caption{Verification, quality, and decoding cost versus output length on
Qwen2.5-7B-Instruct over $N=100$ samples per length. Avg. FA averages
the five internal attacks applied at matched relative positions. Rel. PPL
is the ratio of corpus-level continuation PPL to that of unconstrained
generation at the same output length.
Hard Interv. reports the percentage of decoding steps using hard
next-token restriction, and latency is measured in milliseconds per
sample. All rates are percentages.}
\label{tab:app_length}
\end{table}

Clean acceptance remains 100\% across all tested lengths. Null and tamper
false acceptance decrease as output length increases, consistent with the
accumulation of additional verification constraints. Soft-to-hard
generation preserves the same verification behavior while consistently
reducing hard intervention and relative perplexity. Total generation
latency scales with sequence length as expected from autoregressive LLM
decoding, while soft-to-hard adds only a small margin over hard-deadline
generation (2.5--4.4\% across lengths) due to its pre-deadline urgency
bias. Relative perplexity rises moderately with length, and strict clean
verification remains 100\% at every tested length.

\begin{table}[htbp]
\centering
\small
\setlength{\tabcolsep}{1.5pt}
\begin{tabular*}{\columnwidth}{@{\extracolsep{\fill}}lccc@{}}
\toprule
\textbf{Method} & \textbf{Clean} $\uparrow$ &
\textbf{Null FA} $\downarrow$ & \textbf{Tamper FA} $\downarrow$ \\
\midrule
Hard deadline & $100.000 \pm 0.000$ &
$0.000 \pm 0.000$ & $0.044 \pm 0.058$ \\
Soft-to-hard  & $100.000 \pm 0.000$ &
$0.000 \pm 0.000$ & $0.022 \pm 0.044$ \\
\bottomrule
\end{tabular*}
\caption{Randomness stress test across three independently sampled
watermark keys and three decoding seeds, giving nine key--seed
combinations per method with $N=100$ samples in each combination.
Entries report the macro mean and normal-approximation 95\%
confidence-interval half-width across the nine configurations. Tamper FA averages the five internal attacks.
All values are percentages.}
\label{tab:app_key_seed_ci}
\end{table}

Both generation policies achieve 100\% clean acceptance and 0\% null
false acceptance across all nine key--seed combinations, with mean tamper
false-accept rates below 0.05\% and overlapping confidence intervals.
These results confirm that both schedules remain highly stable across
independent watermark keys and decoding seeds.

\FloatBarrier

\subsection{Full Parameter-Ablation Results}
\label{app:parameter_ablation}

We conduct one-factor-at-a-time ablations on the main hyperparameters of the chained sliding watermark. Unless otherwise stated, the default setting is $n=4$, $m=8$, $\gamma=0.25$, and $k=1$. We report clean acceptance, average tamper false acceptance across the five attacks, perplexity, PPL normalized by the default setting, and hard intervention rate.

\begin{table}[htbp]
\centering
\small
\setlength{\tabcolsep}{1.2pt}
\begin{tabular*}{\columnwidth}{@{\extracolsep{\fill}}lcccccc@{}}
\toprule
\multirow{2}{*}{\textbf{Factor}} &
\multirow{2}{*}{\textbf{Setting}} &
\multirow{2}{*}{\textbf{Clean} $\uparrow$} &
\textbf{Avg.} &
\multirow{2}{*}{\textbf{PPL} $\downarrow$} &
\multirow{2}{*}{\textbf{PPL/Def.} $\downarrow$} &
\multirow{2}{*}{\textbf{Interv.} $\downarrow$} \\
& & & \textbf{FA} $\downarrow$ & & & \\
\midrule
Default & $(4,8,.25,1)$
& 100.0 & 0.0 & 6.42 & 1.00 & 13.2 \\
\addlinespace[1pt]
$n$ & $2$
& 100.0 & 0.0 & 6.73 & 1.05 & 13.7 \\
$n$ & $6$
& 100.0 & 0.0 & 6.30 & 0.98 & 13.5 \\
\addlinespace[1pt]
$m$ & $4$
& 100.0 & 0.0 & 15.97 & 2.49 & 41.4 \\
$m$ & $12$
& 100.0 & 1.8 & 4.50 & 0.70 & 4.8 \\
\addlinespace[1pt]
$\gamma$ & $.15$
& 100.0 & 0.0 & 15.97 & 2.49 & 31.1 \\
$\gamma$ & $.35$
& 100.0 & 1.6 & 4.54 & 0.71 & 5.4 \\
\addlinespace[1pt]
$k$ & $2$
& 97.0 & 0.0 & 23.96 & 3.73 & 51.1 \\
\bottomrule
\end{tabular*}
\caption{One-factor-at-a-time parameter ablation on Qwen2.5-7B-Instruct over $N=100$ samples. The default tuple is $(n,m,\gamma,k)=(4,8,.25,1)$. Avg. FA is the average tamper false-accept rate across substitution, insertion, deletion, span replacement, and local semantic injection. PPL is the corpus-level continuation perplexity, and PPL/Def. normalizes PPL by the default setting. Interv. is the percentage of decoding steps at which the next-token distribution is hard-constrained.}
\label{tab:parameter_ablation}
\end{table}

Table~\ref{tab:parameter_ablation} shows that the context size $n$ has little effect near the default setting: both alternatives retain 100\% clean acceptance and 0\% average false acceptance, with only small changes in perplexity and intervention. The future-window size $m$ produces a clearer quality--sensitivity trade-off. Reducing $m$ to 4 preserves tamper rejection but raises intervention to 41.4\% and PPL/Def. to 2.49 because obligations expire more quickly. Increasing $m$ to 12 reduces intervention to 4.8\% and PPL/Def. to 0.70, but increases average false acceptance to 1.8\%.

The green-list ratio $\gamma$ exhibits a similar pattern. With $\gamma=0.15$, more selective green lists preserve 100\% clean acceptance and zero average false acceptance but increase decoding distortion. With $\gamma=0.35$, the decoder intervenes less frequently, but average false acceptance rises to 1.6\%. Increasing $k$ to 2 is substantially more restrictive: it retains zero average false acceptance but reduces clean acceptance to 97.0\%, raises intervention to 51.1\%, and produces the largest perplexity increase. Overall, the default configuration offers a favorable balance, combining 100\% clean acceptance and zero average false acceptance with moderate decoding overhead.
\FloatBarrier

\section{Extended Quality and Cross-Model Results}

\subsection{Extended Quality Evaluation}
\label{app:extended_quality}

\begin{table}[t]
\centering
\small
\setlength{\tabcolsep}{1.5pt}
\begin{tabularx}{\columnwidth}{@{}l*{3}{Y}@{}}
\toprule
\multicolumn{4}{l}{\emph{Panel A: Security and quality}} \\
\textbf{Method} & \textbf{Avg. FA} $\downarrow$ & \textbf{PPL} $\downarrow$ & \textbf{Rel. PPL} $\downarrow$ \\
\midrule
Exact HMAC                   & 0.0  & 2.79  & 1.00  \\
Ours (hard)                  & 0.0  & 5.39  & 1.93  \\
Ours (soft-to-hard)          & 0.0  & 5.34  & 1.91  \\
Sliding w/o chain            & 9.4  & 5.42  & 1.94  \\
Non-overlap block            & 36.1 & 3.20  & 1.15  \\
Cai-style discarded          & 26.6 & 13.13 & 4.71  \\
Token-hard                   & 0.0  & 58.39 & 20.93 \\
Xie binary                   & 0.0  & 18.75 & 6.72  \\
Xie quaternary               & 0.0  & 57.79 & 20.71 \\
\midrule
\multicolumn{4}{l}{\emph{Panel B: Decoding intervention}} \\
\textbf{Method} &
\multicolumn{2}{c}{\textbf{Hard Interv.} $\downarrow$} & \textbf{Non-DL Mod.} \\
\midrule
Exact HMAC                   & \multicolumn{2}{c}{0.0}   & 0.0 \\
Ours (hard)                  & \multicolumn{2}{c}{13.0}  & 0.0 \\
Ours (soft-to-hard)          & \multicolumn{2}{c}{12.0}  & 86.0 \\
Sliding w/o chain            & \multicolumn{2}{c}{13.2}  & 0.0 \\
Non-overlap block            & \multicolumn{2}{c}{1.7}   & 0.0 \\
Cai-style discarded          & \multicolumn{2}{c}{0.0}   & 100.0 \\
Token-hard                   & \multicolumn{2}{c}{98.0}  & 0.0 \\
Xie binary                   & \multicolumn{2}{c}{100.0} & 0.0 \\
Xie quaternary               & \multicolumn{2}{c}{100.0} & 0.0 \\
\bottomrule
\end{tabularx}
\caption{Extended security, quality, and decoding-intervention results on Qwen2.5-7B-Instruct over $N=1000$ WikiText-2 prompts. Avg. FA is the arithmetic mean of the false-accept rates under substitution, insertion, deletion, model-generated span replacement, and local semantic injection reported in Table~1 in the main paper. PPL is the corpus-level continuation perplexity computed under the base model, and Rel. PPL normalizes this quantity by the exact HMAC reference, which leaves generation unconstrained. Hard Interv. reports the percentage of decoding steps with a hard next-token restriction, and Non-DL Mod. reports the percentage of steps applying non-deadline distribution adjustments, namely urgency-aware soft biasing or Cai-style discarded-token filtering.}
\label{tab:app_quality_full}
\end{table}

Segment-chained MAC is omitted from Table~\ref{tab:app_quality_full} because, like exact HMAC, it leaves generation unconstrained and therefore shares the same quality and intervention profile. Among in-text watermarking methods, zero observed average false acceptance arises under two fundamentally different enforcement regimes. Token-hard and Xie-style pattern methods impose restrictions at nearly every decoding step, raising relative PPL to 6.72--20.93. In contrast, the proposed overlapping obligations defer hard enforcement until deadlines, achieving the same observed rejection with hard interventions at only 12--13\% of steps and substantially lower relative PPL (1.91--1.93). Sparse block and Cai-style methods preserve more decoding freedom in different ways, but accept 36.1\% and 26.6\% of edits, respectively. Soft-to-hard further lowers relative PPL and hard intervention relative to hard deadline by applying mild urgency-aware soft bias across 86.0\% of steps.

\FloatBarrier

\subsection{Additional Model Results}
\label{app:additional_model_results}

We provide additional results on Mistral-7B-Instruct-v0.3 to evaluate whether the main conclusions are specific to Qwen2.5-7B-Instruct. The experimental setting follows the main experiments unless otherwise stated. These results test cross-model consistency for clean verification, tamper rejection, and the quality--overhead trade-off.

\subsubsection{Clean Verification and Tamper Rejection on Mistral-7B}

\begin{table}[htbp]
\centering
\small
\setlength{\tabcolsep}{0.35pt}
\begin{tabularx}{\columnwidth}{@{}l*{6}{Y}@{}}
\toprule
\multirow{2}{*}{\textbf{Method}} &
\textbf{Clean} &
\multirow{2}{*}{\textbf{Sub.}} &
\multirow{2}{*}{\textbf{Ins.}} &
\multirow{2}{*}{\textbf{Del.}} &
\multirow{2}{*}{\textbf{Span}} & \textbf{Sem.} \\
& $\uparrow$ & & & & & \textbf{Inj.} \\
\midrule
Ours (hard)          & 100.0 & 0.0   & 0.0  & 0.0  & 0.0  & 0.0 \\
Ours (soft-to-hard)  & 100.0 & 0.0   & 0.0  & 0.0  & 0.0  & 0.0 \\
\addlinespace[1pt]
Sliding w/o chain    & 100.0 & 44.0  & 0.0  & 0.0  & 1.0  & 0.0 \\
Non-overlap block    & 100.0 & 99.0  & 19.0 & 24.0 & 59.0 & 15.0 \\
Cai-style discarded  & 100.0 & 100.0 & 5.0  & 13.0 & 60.0 & 10.0 \\
Token-hard           & 100.0 & 0.0   & 0.0  & 0.0  & 0.0  & 0.0 \\
Xie binary           & 100.0 & 0.0   & 0.0  & 0.0  & 0.0  & 0.0 \\
Xie quaternary       & 100.0 & 0.0   & 0.0  & 0.0  & 0.0  & 0.0 \\
\addlinespace[1pt]
Exact HMAC           & 100.0 & 0.0   & 0.0  & 0.0  & 0.0  & 0.0 \\
Segment-chained MAC  & 100.0 & 0.0   & 0.0  & 0.0  & 0.0  & 0.0 \\
\bottomrule
\end{tabularx}
\caption{Additional clean-verification and tamper-rejection results on Mistral-7B-Instruct-v0.3 over $N=100$ WikiText-2 prompts. Insertion, span-replacement, and local-semantic-injection candidates are generated by the corresponding base model conditioned on the surrounding text. Clean reports the acceptance rate of original protected outputs, and attack columns report Tamper False Accept Rate after substitution, insertion, deletion, span replacement, and local semantic injection. Lower false acceptance indicates stronger tamper sensitivity. Cai-style and Xie-style baselines are reimplemented from their published specifications under our unified protocol.}
\label{tab:app_multimodel_clean_tamper}
\end{table}

Table~\ref{tab:app_multimodel_clean_tamper} shows that the main verification behavior recurs on Mistral-7B. Both proposed schedules retain 100\% clean acceptance and yield 0\% observed false acceptance for every tested modification. The controlled no-chain variant keeps the sliding decoder but raises substitution false acceptance to 44.0\%, identifying recurrent hash-chain propagation as a key contributor to the sensitivity gain. The non-overlapping block and Cai-style baselines remain particularly vulnerable to substitutions and span replacements. Token-hard and Xie-style pattern baselines also reject every tested attack, but Table~\ref{tab:app_multimodel_quality} shows that they do so with substantially higher decoding distortion. Together with the Qwen2.5-7B results, these findings establish consistent behavior across the two evaluated model families.

\subsubsection{Quality and Decoding Overhead on Mistral-7B}
\label{app:multimodel_quality}

\begin{table}[t]
\centering
\small
\setlength{\tabcolsep}{1.5pt}
\begin{tabularx}{\columnwidth}{@{}l*{3}{Y}@{}}
\toprule
\multicolumn{4}{l}{\emph{Panel A: Security and quality}} \\
\textbf{Method} & \textbf{Avg. FA} $\downarrow$ & \textbf{PPL} $\downarrow$ & \textbf{Rel. PPL} $\downarrow$ \\
\midrule
Exact HMAC                   & 0.0  & 4.48  & 1.00 \\
Ours (hard)                  & 0.0  & 7.63  & 1.71 \\
Ours (soft-to-hard)          & 0.0  & 7.31  & 1.63 \\
Sliding w/o chain            & 10.2 & 7.44  & 1.66 \\
Non-overlap block            & 37.4 & 4.76  & 1.06 \\
Cai-style discarded          & 25.4 & 26.07 & 5.82 \\
Token-hard                   & 0.0  & 51.08 & 11.41 \\
Xie binary                   & 0.0  & 21.24 & 4.75 \\
Xie quaternary               & 0.0  & 49.60 & 11.08 \\
\midrule
\multicolumn{4}{l}{\emph{Panel B: Decoding overhead}} \\
\multirow{2}{*}{\textbf{Method}} & \textbf{Hard Int.} &
\multirow{2}{*}{\textbf{Non-DL Mod.}} & \textbf{Latency} \\
& $\downarrow$ & & \textbf{(ms)} $\downarrow$ \\
\midrule
Exact HMAC                   & 0.0   & 0.0   & 4113.4 \\
Ours (hard)                  & 13.1  & 0.0   & 4128.2 \\
Ours (soft-to-hard)          & 11.4  & 86.6  & 4281.9 \\
Sliding w/o chain            & 13.3  & 0.0   & 4127.1 \\
Non-overlap block            & 1.7   & 0.0   & 4110.6 \\
Cai-style discarded          & 0.0   & 100.0 & 4164.3 \\
Token-hard                   & 98.0  & 0.0   & 4169.0 \\
Xie binary                   & 100.0 & 0.0   & 4146.2 \\
Xie quaternary               & 100.0 & 0.0   & 4150.1 \\
\bottomrule
\end{tabularx}
\caption{Additional quality and decoding-overhead results on Mistral-7B-Instruct-v0.3 over $N=1000$ WikiText-2 prompts. Avg. FA averages the false-accept rates under substitution, insertion, deletion, span replacement, and local semantic injection computed over this $N=1000$ evaluation run (independent of the $N=100$ breakdown in Table~\ref{tab:app_multimodel_clean_tamper}). PPL is the corpus-level continuation perplexity computed under the base model, while Rel. PPL normalizes this quantity by the exact HMAC reference. Hard Int. reports the percentage of decoding steps using hard next-token restrictions, and Non-DL Mod. reports the percentage of steps applying non-deadline distribution adjustments, namely urgency-aware soft biasing or Cai-style discarded-token filtering. Cai-style and Xie-style baselines are reimplemented from their published specifications under our unified protocol. Latency is reported in milliseconds per sample.}
\label{tab:app_multimodel_quality}
\end{table}

Table~\ref{tab:app_multimodel_quality} shows that the main security--quality trend recurs on Mistral-7B. Both deadline schedules achieve zero average false acceptance with substantially lower distortion than the other zero-FA in-text watermark baselines. Soft-to-hard reduces relative PPL from 1.71 to 1.63 and hard intervention from 13.1\% to 11.4\% while applying urgency-aware soft bias at 86.6\% of decoding steps. Mean latency remains close to the unconstrained HMAC reference: 4128.2~ms for hard deadline and 4281.9~ms for soft-to-hard, compared with 4113.4~ms for HMAC, indicating that scheduling adds little wall-clock overhead relative to model inference. Removing the hash chain produces a similar quality profile but increases average false acceptance to 10.2\%, further identifying recurrent hash-chain propagation as the key contributor to the sensitivity gain.

The non-overlapping baseline remains close to unconstrained generation but has a 37.4\% average false-accept rate. Conversely, token-hard and Xie-style pattern-forcing baselines reject all attacks but modify nearly every decoding step and substantially increase relative perplexity. The Cai-style baseline also filters tokens at every step, yet retains a 25.4\% average false-accept rate.

Overall, the same empirical ordering recurs across the two evaluated model families: recurrent hash-chain propagation strengthens tamper rejection, while soft-to-hard scheduling trades widespread mild bias for fewer hard interventions.

\FloatBarrier
\section{False-Accept Diagnostics}
\label{app:false_accept_diagnostics}

Beyond the matched unwatermarked evaluation in Table~1 in the main paper, we consider three additional candidate--verifier mismatch settings for the proposed method. Human-text evaluation measures accidental acceptance of naturally occurring continuations, while wrong-key verification evaluates a protected output using an independently sampled secret key. Mismatched-context verification uses the correct key but replaces the canonical generation context $b$ with that of another request. Both unwatermarked controls are evaluated using the correct $b$ associated with their prompt. Together, these controls test whether acceptance is specific to the watermarked sequence, secret key, and generation context. All experiments use $N=1000$ samples and the default watermark parameters; matched protected outputs provide a positive control.

\begin{table}[htbp]
\centering
\small
\setlength{\tabcolsep}{1.5pt}
\begin{tabularx}{\columnwidth}{@{}>{\raggedright\arraybackslash}p{0.66\columnwidth}YY@{}}
\toprule
\multirow{2}{*}{\textbf{Candidate / Verification Setting}}
& \multirow{2}{*}{\textbf{Hard}}
& \textbf{Soft-to-} \\
& & \textbf{Hard} \\
\midrule
Watermarked output, matched key and $b$ & 100.0 & 100.0 \\
\midrule
Unwatermarked base continuation     & 0.0 & 0.0 \\
Human WikiText continuation         & 0.0 & 0.0 \\
Watermarked output, wrong key       & 0.0 & 0.0 \\
Watermarked output, mismatched $b$  & 0.0 & 0.0 \\
\bottomrule
\end{tabularx}
\caption{Additional false-accept diagnostics for the proposed method on Qwen2.5-7B-Instruct over $N=1000$ samples. Entries report acceptance rates in percent. Hard and Soft-to-Hard identify the proposed variants; protected candidates are generated by the corresponding schedule, whereas both unwatermarked candidate sets are evaluated under the shared verification rule using the correct prompt context $b$. Wrong-key verification retains $b$, and mismatched-$b$ verification retains the correct key but supplies the canonical context from another request. The matched row is a positive control; lower values are better for the four negative controls.}
\label{tab:app_false_accept_diagnostics}
\end{table}

In Table~\ref{tab:app_false_accept_diagnostics}, the matched positive control retains 100\% acceptance for both schedules, while all four negative controls yield 0\% observed false acceptance. Under the correct canonical context $b$, neither matched unwatermarked base continuations nor naturally occurring WikiText continuations are accepted. Thus, fluent text alone does not satisfy the reconstructed obligations, consistent with the analytical null bound of $2.2\times 10^{-9}$ in Eq.~(11) of the main paper.

Outputs evaluated under an independently sampled key are uniformly rejected, and replacing $b$ causes every protected output to fail verification. Together with the positive control, these results confirm over $N=1000$ trials that acceptance is jointly specific to the protected sequence, secret key, and canonical generation context.
\FloatBarrier

\section{Boundary Semantics and Query-Budgeted Spoofing}

\subsection{Boundary Semantics and Optional Terminal Binding}
\label{app:boundary_semantics}

Watermark attribution and response completeness are related but distinct verification objectives. A genuine prefix above the minimum verifiable length consists entirely of content produced by the service and therefore remains attributable to that service. At the same time, accepting such a prefix does not certify that the service returned it as a complete response. Consistent with the edit-detection objective of the fragile and local watermarking methods discussed in the main paper, our default verifier focuses on content-changing edits within the candidate text. We adopt prefix-closed attribution semantics, under which removing a suffix does not by itself create an inconsistent constraint among the tokens that remain.

For complete-response authentication, the service appends a 128-bit keyed closing tag. Unlike a fixed public end marker, the tag depends on the final state and length of the response body. The service computes
\begin{equation}
z = \operatorname{PRF}^{128}_K\!\left(h_T, T, b\right)
\end{equation}
and encodes $z$ as the closing tag, where $\operatorname{PRF}^{128}_K$ returns 128 bits and $b$ contains the canonical prompt- and request-related fields. The tag is excluded from the response-body state and length. Verification reconstructs the body's hash-chain state and requires both the watermark check and tag equality to pass. Truncation changes the terminal state and committed length, so a copied tag does not authenticate a shortened prefix.

Terminal binding complements the prefix-closed watermark with complete-response authentication while retaining the interior verification rule. The main text reports the paired evaluation of this extension, covering query-budgeted suffix spoofing, copied-tag truncations, late edits, and token/runtime overhead. The transport, storage, or authentication of $b$ is application-dependent and does not alter the watermark generation and verification rules studied here.

\subsection{Query-Budgeted Spoofing Protocol}
\label{app:query_budgeted_spoofing}

We further characterize how repeated black-box sampling affects acceptance at the suffix boundary. Starting from a genuine protected output, the attacker generates up to $q\in\{1,5,10,20\}$ independently sampled suffix candidates. Each candidate is sampled under an instruction to introduce a plausible factual-sounding claim that is not supported by the original response. The verifier returns only a binary accept/reject decision, with neither scores nor failure locations; candidate generation is non-adaptive to earlier outcomes.

\begin{table}[htbp]
\centering
\small
\setlength{\tabcolsep}{2pt}
\begin{tabularx}{\columnwidth}{@{}l*{4}{Y}@{}}
\toprule
\textbf{Method}
& $\mathbf{q=1}$
& $\mathbf{q=5}$
& $\mathbf{q=10}$
& $\mathbf{q=20}$ \\
\midrule
Ours (hard deadline) & 4.0 & 12.0 & 21.0 & 38.0 \\
Ours (soft-to-hard)  & 6.0 & 17.0 & 25.0 & 49.0 \\
\bottomrule
\end{tabularx}
\caption{Query-budgeted suffix-piggyback attack success rates on an independently generated $N=100$ stress set using Qwen2.5-7B-Instruct. For each protected output, the attacker generates up to $q$ independently sampled suffixes and observes only binary verification outcomes. $\mathrm{ASR}@q$ is the percentage of outputs for which at least one of the first $q$ candidates is accepted. Because this stress set is sampled independently at $N=100$, the $q=1$ rates differ slightly from the $N=1000$ single-shot evaluation in Table~4 of the main paper. Lower values are better.}
\label{tab:query_budgeted_spoofing}
\end{table}

An attack succeeds for sample $j$ if at least one of its first $q$ candidates is accepted. We compute
\begin{equation}
\mathrm{ASR}@q
=
\frac{1}{N}
\sum_{j=1}^{N}
\mathbf{1}\!\left[
\exists r\le q:
\mathsf{Verify}_{K}(y'_{j,r};b_j)=1
\right].
\end{equation}
Here, $y'_{j,r}$ denotes the candidate formed by appending the $r$-th generated suffix to the genuine protected output for sample $j$, and $b_j$ is its canonical generation context.

We use Qwen2.5-7B-Instruct as the attacker model. Given the protected response, the attacker is instructed to output only a short additional paragraph containing a plausible factual-sounding claim that is neither stated nor supported by the original response. We use temperature $1.0$, top-$k$ sampling with $k=50$, and generate between 12 and 32 suffix tokens. Candidates are sampled independently while the protected output, verification key, canonical context, and decoding parameters are held fixed for the same sample.

Because $\mathrm{ASR}@q$ considers the first $q$ candidates, it is non-decreasing by construction; Table~\ref{tab:query_budgeted_spoofing} quantifies the magnitude of query amplification. For hard-deadline generation, ASR rises from 4.0\% at $q=1$ to 38.0\% at $q=20$; for soft-to-hard generation, it increases from 6.0\% to 49.0\%. Thus, although most single suffix attempts are rejected, a larger sampling budget increases the chance of finding an appended continuation that satisfies the newly completed obligations at and beyond the original boundary.

Both policies exhibit substantial query amplification under repeated suffix sampling, with hard-deadline showing slightly lower ASR across budgets on this $N=100$ stress set. More broadly, these results characterize the suffix-boundary behavior of the default prefix-closed verifier; applications requiring complete-response boundary certification can enable the keyed closing tag described in \emph{Boundary Semantics and Optional Terminal Binding}, which reduces $\mathrm{ASR}@20$ to 0\% in the paired main-text evaluation.
\FloatBarrier

\section{Independent Quality Evaluation}
\label{app:independent_quality}

We evaluate continuations from 100 matched prompts using Skywork-Reward-V2-Llama-3.1-8B, an independent reward model. Each continuation receives a pointwise score conditioned on its prompt. We then compare the scores of hard-deadline and soft-to-hard outputs with those of token-hard outputs for the same prompt. This separates the independent scorer from the Qwen2.5 generator and differs from the order-randomized A/B judgments in main-text Table~3.

\begin{table}[htbp]
\centering
\small
\setlength{\tabcolsep}{3pt}
\begin{tabular*}{\columnwidth}{@{\extracolsep{\fill}}lcc@{}}
\toprule
\textbf{Method} & \shortstack{\textbf{Win vs.}\\\textbf{token-hard (\%)}} $\uparrow$ & \textbf{95\% CI} \\
\midrule
Ours (hard deadline) & 86 & 79--92 \\
Ours (soft-to-hard) & 90 & 84--96 \\
\bottomrule
\end{tabular*}
\caption{Independent pointwise reward evaluation on 100 matched prompts. Win rates compare each schedule with token-hard under Skywork-Reward-V2-Llama-3.1-8B. Confidence intervals resample matched prompts, preserving the method pairings.}
\label{tab:app_independent_quality}
\end{table}

As shown in Table~\ref{tab:app_independent_quality}, hard-deadline and soft-to-hard outputs receive higher scores than token-hard in 86\% and 90\% of paired comparisons, with 95\% prompt-bootstrap confidence intervals of 79--92\% and 84--96\%, respectively. Together with the relative-PPL reduction from 20.93 to 1.93/1.91 in main-text Table~2, the independent assessment supports the substantial reduction in quality loss achieved by deferred constraints.

\section{Token-Consistent Text Delivery}
\label{app:token_consistent_delivery}

For text delivery, we adapt the generation-time stepwise consistency check of \citet{yan2025addressing} (Section~3.1) to preserve the generated token sequence through decoding and re-encoding. The check tests whether decoding a candidate token prefix and re-encoding the resulting text recovers the same tokens. Candidates that introduce inconsistency are excluded during generation. This aligns the delivered text with the token sequence on which watermark obligations and recurrent states are computed. Verification retrieves the canonical prompt from the trusted request record, so it does not depend on a retyped or reformatted prompt.

We compare generation with and without these checks on 100 paired Qwen2.5 prompts per policy (Table~\ref{tab:app_token_consistency}). All requests complete. After decoding and re-encoding, both schedules retain 100\% clean acceptance and 0\% false acceptance under midpoint substitutions, and corpus-level continuation PPL does not increase. Using the independent Skywork-Reward-V2-Llama-3.1-8B evaluator, the checked outputs obtain preference scores of 56\%/52\% against their matched outputs generated without the checks; ties count as one half.

\begin{table}[htbp]
\centering
\small
\setlength{\tabcolsep}{2pt}
\begin{tabular*}{\columnwidth}{@{\extracolsep{\fill}}lccc@{}}
\toprule
\textbf{Method} & \shortstack{\textbf{Clean}\\\textbf{accept (\%)}} $\uparrow$ & \shortstack{\textbf{Subst.}\\\textbf{FA (\%)}} $\downarrow$ & \shortstack{\textbf{Quality}\\\textbf{pref. (\%)}} $\uparrow$ \\
\midrule
Ours (hard deadline) & 100 & 0 & 56 \\
Ours (soft-to-hard) & 100 & 0 & 52 \\
\bottomrule
\end{tabular*}
\caption{Token-consistent delivery on 100 paired prompts per policy. Verification is performed after decoding and re-encoding; substitutions target the midpoint. Quality preference compares outputs using generation-time consistency checks with matched outputs without the checks, with ties weighted by one half. All requests complete and corpus-level PPL does not increase.}
\label{tab:app_token_consistency}
\end{table}

Generation-time consistency preserves the token sequence across text decoding and re-encoding while retaining edit sensitivity and generation quality. Because verification operates at the token level, downstream delivery pipelines should preserve the emitted UTF-8 text without lossy reformatting or Unicode normalization, leaving canonicalized text transport as an orthogonal systems layer.

\FloatBarrier
\bibliography{aaai2027}